\documentclass[aps,prc,twocolumn,amsmath,amssymb,superscriptaddress,floatfix,nofootinbib]{revtex4-2}

\usepackage{graphicx}
\usepackage{lineno}
\usepackage[colorlinks=true, linkcolor=blue, citecolor=blue, urlcolor=blue]{hyperref}
\usepackage[T1]{fontenc}
\begin{document}

\title{Universal scaling of the centrifugal barrier in proton, $\alpha$, and cluster radioactivity}

\author{J.\ C.\ Deng}
\affiliation{School of Nuclear Science and Technology, Lanzhou University, Lanzhou 730000, China}

\author{W.\ Q.\ Zhang}
\email{zwqzwq@impcas.ac.cn}
\affiliation{State Key Laboratory of Heavy Ion Science and Technology, Institute of Modern Physics, Chinese Academy of Sciences, Lanzhou 730000, China}
\affiliation{University of Chinese Academy of Sciences, Beijing 100049, China}

\author{C.\ Qi}
\affiliation{Department of Physics, KTH Royal Institute of Technology, SE-10691 Stockholm, Sweden}

\author{Z.\ Liu}
\affiliation{State Key Laboratory of Heavy Ion Science and Technology, Institute of Modern Physics, Chinese Academy of Sciences, Lanzhou 730000, China}
\affiliation{University of Chinese Academy of Sciences, Beijing 100049, China}

\date{\today}

\begin{abstract}
The centrifugal barrier can change charged-particle decay half-lives by orders of magnitude. Within the $R$-matrix theory, its effect can be calculated exactly from the Coulomb-Hankel functions. For systematic studies, however, a compact analytic form is preferable. It shows how the effect scales with the masses and charges of the decay products and with the decay energy, and it can be built directly into a simple decay formula. From the leading-order WKB expansion of the Coulomb-Hankel function, we show that the centrifugal correction to the universal decay law (UDL) is approximately proportional to $l(l+1)/\rho'$. The exact Coulomb-Hankel results show that this form holds with nearly the same coefficient for proton, $\alpha$, and heavier-cluster emission. We compare this term with the $\rho'\sqrt{l(l+1)}$ and $l(l+1)$ terms used in the literature by fitting experimental half-lives of the three decay modes. The three terms perform similarly within each decay mode. In fits that combine decay modes with a common set of coefficients, however, the $l(l+1)/\rho'$ term gives the lowest root-mean-square deviation in all cases. When all three modes are fitted together, it reduces the deviation from 1.607 for the original UDL to 0.963, compared with 1.559 and 1.191 for the other two terms. We therefore recommend the UDL with the $l(l+1)/\rho'$ term as a unified decay formula for proton, $\alpha$, and heavier-cluster radioactivity.
\end{abstract}

\maketitle

\section{Introduction}
Radioactive emission of charged particles, ranging from protons and $\alpha$ particles to heavier clusters, can be described within a common $R$-matrix framework in terms of the formation amplitude of an outgoing channel and its penetration through the external barrier~\cite{Thomas1954,Lane1958}. Within this framework, the formation amplitude evaluated at a matching radius near the nuclear surface reflects the underlying nuclear structure, whereas the penetrability is governed by the Coulomb and, for nonzero orbital angular momentum, centrifugal barriers~\cite{Lovas1998}. Although the formation mechanisms differ between composite-cluster and single-proton emission, the external relative motion can be described by the same Coulomb--Hankel formalism~\cite{Delion2006Review,Qi2019Review}.

Based on the $R$-matrix description of charged-particle emission, the universal decay law (UDL) for $\alpha$ and heavier-cluster radioactivity was developed in Ref.~\cite{Qi2009UDL} using an analytic approximation to the $l=0$ Coulomb--Hankel function. The UDL was subsequently extended to proton radioactivity in Ref.~\cite{Qi2012Proton}, where an angular-momentum-dependent term proportional to $l(l+1)/\rho'$ was introduced by accounting for the centrifugal barrier in the Coulomb--Hankel function; here $\rho'$ is one of the UDL variables defined in Sec.~\ref{sec:theory}. The systematics of proton radioactivity were later examined through a multilinear analysis of the formation amplitudes extracted from experimental half-lives~\cite{Amaro2023}. For $\alpha$ and heavier-cluster radioactivity, angular-momentum terms proportional to $\rho'\sqrt{l(l+1)}$~\cite{Soylu2021} and $l(l+1)$~\cite{Ma2023,JAIN2023122597,Ismail2025} have been used in the UDL. Although these parametrizations can achieve good agreement with experimental data for the decay modes considered, their applicability to a unified description of proton, $\alpha$, and heavier-cluster radioactivity has not been systematically investigated. Such a unified description is of practical value for predicting the competition between decay modes in unknown nuclei and for guiding experimental searches for new isotopes~\cite{Zhang2024Prediction}.

In principle, the angular-momentum dependence of the penetrability requires no approximation: the Coulomb--Hankel function $H_l^+$ can be evaluated numerically for any $l$, as is done in microscopic and semimicroscopic calculations of decay widths~\cite{Delion2006Review,Qi2019Review}. An analytic approximation is nevertheless useful for two reasons. First, it shows explicitly how the centrifugal effect depends on the masses and charges of the decay products and on the decay energy, which the numerical Coulomb functions do not reveal. Second, it allows the effect to be included in a compact decay formula with a few global coefficients, which is the aim of the UDL. The question is therefore which simple form of the angular-momentum term keeps the correct scaling with these quantities; the three forms above differ precisely in this respect.

In this work, we derive the leading-order angular-momentum term from the WKB expansion of the Coulomb--Hankel function, which gives the $l(l+1)/\rho'$ dependence. Tests against the exact Coulomb--Hankel functions show that its coefficient is nearly the same for proton, $\alpha$, and heavier-cluster emission. We then compare the original UDL with the three angular-momentum-dependent parametrizations, fitting each decay mode separately and combinations of modes with a common set of coefficients. While all three forms of the angular-momentum term improve the description of individual decay modes to a comparable degree, the $l(l+1)/\rho'$ term yields the lowest root-mean-square deviation (RMSD) for all four combinations of decay modes. These findings support the theoretically motivated $l(l+1)/\rho'$ term for a unified UDL parametrization of charged-particle radioactivity.

\section{Theoretical framework}
\label{sec:theory}

The original UDL is written as $\log_{10}T_{1/2}=a\chi'+b\rho'+d$, where $\chi'=Z_cZ_d\sqrt{A/Q}$ and $\rho'=\sqrt{AZ_cZ_d(A_d^{1/3}+A_c^{1/3})}$, with the reduced mass number $A=A_cA_d/(A_c+A_d)$. Here $Q$ is the decay energy, $A_c$ and $Z_c$ are the mass and charge numbers of the emitted particle, and $A_d$ and $Z_d$ are those of the daughter nucleus. To account for the angular-momentum dependence, we consider the generalized form
\begin{equation}
\log_{10}T_{1/2}=a\chi'+b\rho'+cf_l+d,
\label{eq1}
\end{equation}
where $a$, $b$, $c$, and $d$ are fitted coefficients, $f_l$ represents the angular-momentum-dependent term, and $l$ is the orbital angular momentum carried by the emitted particle. Throughout this work, $T_{1/2}$ is expressed in seconds, $Q$ in MeV, and $l$ in units of $\hbar$. We consider the following four forms of $f_l$:
\begin{equation}
\begin{aligned}
f_l &= 0,\\
f_l &= l(l+1)/\rho',\\
f_l &= \rho'\sqrt{l(l+1)},\\
f_l &= l(l+1).
\end{aligned}
\label{eq2}
\end{equation}
The first form corresponds to the original UDL~\cite{Qi2009UDL}; the $l(l+1)/\rho'$ term was introduced in Ref.~\cite{Qi2012Proton}, the $\rho'\sqrt{l(l+1)}$ term in Ref.~\cite{Soylu2021}, and the $l(l+1)$ term in Refs.~\cite{Ma2023,JAIN2023122597,Ismail2025}.

To investigate the angular-momentum dependence, we start from the $R$-matrix expression for the partial decay half-life~\cite{Qi2009UDL,Qi2012Proton,Delion2006Proton}:
\begin{equation}
T_{1/2}=\frac{\ln 2}{v}\left|\frac{H_l^+(\chi,\rho)}{RF_l(R)}\right|^2,
\label{eq3}
\end{equation}
where $v=\sqrt{2Q/\mu}$ is the relative velocity between the emitted particle and the daughter nucleus, $R$ is the matching radius, and $F_l(R)$ is the formation amplitude. Here $\chi=2Z_cZ_de^2/(\hbar v)$ is the Coulomb parameter and $\rho=\mu vR/\hbar$ is the dimensionless radial variable, with $\mu$ being the reduced mass. Since the original UDL was derived using the $l=0$ Coulomb--Hankel function $H_0^+(\chi,\rho)$~\cite{Qi2009UDL}, we isolate the centrifugal-barrier contribution by writing
\begin{equation}
f_l\propto\log_{10}\left|\frac{H_l^+(\chi,\rho)}{H_0^+(\chi,\rho)}\right|^2,
\label{eq4}
\end{equation}
without explicitly treating the $l$ dependence of $F_l(R)$.

To leading order in the centrifugal term, the WKB approximation for the Coulomb--Hankel function gives~\cite{Delion2006Proton,Froman1957,Delion2026Proton}
\begin{equation}
H_l^+(\chi,\rho)\simeq H_0^+(\chi,\rho)
\exp\left[\frac{l(l+1)}{\chi}\tan\beta\right],
\label{eq5}
\end{equation}
where $\cos^2\beta=\rho/\chi$. To examine the accuracy of Eq.~\eqref{eq5}, we compare the exact centrifugal correction $\Delta_l$ with its leading-order approximation $\Delta_l^{(1)}$:
\begin{equation}
\begin{aligned}
&\Delta_l = \log_{10}\left|\frac{H_l^+(\chi,\rho)}{H_0^+(\chi,\rho)}\right|^2,\\
&\Delta_l^{(1)} = \frac{2l(l+1)}{\chi\ln10}\tan\beta.
\end{aligned}
\label{eq6}
\end{equation}
Two representative parameter sets are considered for proton ($A_d=150$, $Z_d=70$, $Q_p=1.5$ MeV) and $\alpha$ ($A_d=200$, $Z_d=80$, $Q_\alpha=8$ MeV) emission. The matching radius is chosen as the touching distance $R=R_0=r_0(A_d^{1/3}+A_c^{1/3})$, with the radius parameter $r_0=1.2$ fm. As shown in Table~\ref{tab:wkb}, although the difference between $\Delta_l$ and $\Delta_l^{(1)}$ increases with $l$, it remains below unity up to $l=6$ for proton emission (a relative deviation of about 16\%) and well below unity even at $l=10$ for $\alpha$ emission (within 7\%). The corresponding deviations for heavier-cluster emission are even smaller (about 1\% for typical cases), although $\chi/\rho\approx2$ there, where the WKB approximation to the individual Coulomb functions becomes inaccurate~\cite{Delion2026Proton}. Most observed proton and $\alpha$-decay transitions fall within these angular-momentum ranges~\cite{Delion2006Review,Qi2012Proton,Soylu2021}. This supports the use of the leading-order approximation in Eq.~\eqref{eq5} to capture the dominant centrifugal-barrier dependence.

\begin{table}[t]
\caption{Comparison of the exact centrifugal correction $\Delta_l$ and its leading-order approximation $\Delta_l^{(1)}$ defined in Eq.~\eqref{eq6}. The parameters $(\chi,\rho)$ are $(17.942,2.023)$ for proton emission and $(35.284,10.932)$ for $\alpha$ emission.}
\label{tab:wkb}
\centering
\small
\setlength{\tabcolsep}{4pt}
\renewcommand{\arraystretch}{1.05}
\begin{tabular}{c@{\hspace{14pt}}cc c@{\hspace{12pt}}cc}
\hline\hline
 & \multicolumn{2}{c}{Proton decay} && \multicolumn{2}{c}{$\alpha$ decay} \\
\cline{2-3}\cline{5-6}
$l$ & $\Delta_l$ & $\Delta_l^{(1)}$ && $\Delta_l$ & $\Delta_l^{(1)}$ \\
\hline
 1 & 0.257 & 0.272 && 0.072 & 0.073 \\
 2 & 0.763 & 0.815 && 0.215 & 0.220 \\
 3 & 1.502 & 1.630 && 0.429 & 0.441 \\
 4 & 2.454 & 2.716 && 0.713 & 0.735 \\
 5 & 3.597 & 4.074 && 1.065 & 1.102 \\
 6 & 4.913 & 5.704 && 1.483 & 1.543 \\
 7 & 6.380 & 7.605 && 1.967 & 2.058 \\
 8 & 7.984 & 9.778 && 2.514 & 2.645 \\
 9 & 9.709 & 12.223 && 3.122 & 3.307 \\
10 & 11.542 & 14.939 && 3.788 & 4.042 \\
\hline\hline
\end{tabular}
\end{table}

At leading order, Eqs.~\eqref{eq4}--\eqref{eq6} give
\begin{equation}
f_l\propto\frac{l(l+1)}{\sqrt{\chi\rho}}
\sqrt{1-\frac{\rho}{\chi}}.
\label{eq7}
\end{equation}
With $\mu\simeq m_u A$, where $m_u$ is the atomic mass unit, and $R=R_0$, we obtain
\begin{equation}
\sqrt{\chi\rho}\simeq\sqrt{\frac{2m_ue^2r_0}{\hbar^2}}\sqrt{AZ_cZ_d(A_d^{1/3}+A_c^{1/3})}\propto\rho'.
\label{eq8}
\end{equation}
The square-root factor in Eq.~\eqref{eq7} depends on $\rho/\chi=Q/V_C(R_0)$, where $V_C(R_0)=Z_cZ_de^2/R_0$ is the Coulomb potential at the touching distance. For typical cases (see Sec.~\ref{sec:data}), this factor is about 0.95 for proton emission, 0.8--0.95 for $\alpha$ emission, and 0.6--0.75 for heavier-cluster emission. This variation is much weaker than that of $1/\sqrt{\chi\rho}$, which changes by a factor of about 20 between proton and heavier-cluster emission, so the square-root factor is approximated by a constant; the accuracy of this approximation is checked below against the exact Coulomb--Hankel functions. Combining Eqs.~\eqref{eq7} and \eqref{eq8} and absorbing the constant factors into the fitted coefficient $c$ in Eq.~\eqref{eq1}, we obtain the leading-order form $f_l=l(l+1)/\rho'$. The above derivation shows that the second form of $f_l$ in Eq.~\eqref{eq2} follows from the $R$-matrix framework at leading order in the centrifugal term.

Equations~\eqref{eq7} and \eqref{eq8} also determine the size of $c$. With $r_0=1.2$ fm, $\sqrt{\chi\rho}=0.2875\rho'$, so the leading-order coefficient is $c^{(1)}=3.02\sqrt{1-\rho/\chi}$. Evaluating $\Delta_l$ in Eq.~\eqref{eq6} with the exact Coulomb--Hankel functions for transitions with $l>0$ and writing it as $\Delta_l=c_{\rm eff}l(l+1)/\rho'$, we obtain $c_{\rm eff}\approx2.4$--2.7 for proton emission, 2.4--2.8 for $\alpha$ emission, and 2.0--2.3 for heavier-cluster emission. The exact centrifugal correction thus follows the $l(l+1)/\rho'$ form with a coefficient that changes by less than 40\% across the three decay modes, while $\rho'$ changes by a factor of about 20. By contrast, reproducing the same $\Delta_l$ with the $l(l+1)$ term would require a coefficient decreasing from 0.11--0.16 for proton emission to 0.005--0.010 for heavier-cluster emission. With the $\rho'\sqrt{l(l+1)}$ term, the required coefficient would decrease by about three orders of magnitude.

\begin{table*}[htb]
\caption{Fitted coefficients and RMSD values for the four UDL parametrizations corresponding to the forms of $f_l$ in Eq.~\eqref{eq2}. The number of cases for each decay mode is given in parentheses. The lowest RMSD for each dataset is highlighted in bold.}
\label{tab:fitting_results}
\centering
\small
\begin{tabular*}{\textwidth}{@{\extracolsep{\fill}}llccccc@{}}
\hline\hline
Dataset & $f_l$ & $a$ & $b$ & $c$ & $d$ & RMSD \\
\hline
proton (47) & $0$ & 0.240 & $-0.274$ & -- & $-11.81$ & 1.305 \\
 & $l(l+1)/\rho'$ & 0.399 & $-0.545$ & 2.515 & $-17.84$ & 0.460 \\
 & $\rho'\sqrt{l(l+1)}$ & 0.401 & $-0.523$ & 0.0331 & $-18.90$ & 0.438 \\
 & $l(l+1)$ & 0.402 & $-0.603$ & 0.119 & $-16.82$ & $\mathbf{0.432}$ \\
\hline
$\alpha$ (226) & $0$ & 0.437 & $-0.390$ & -- & $-26.71$ & 0.906 \\
 & $l(l+1)/\rho'$ & 0.437 & $-0.396$ & 5.045 & $-26.60$ & 0.672 \\
 & $\rho'\sqrt{l(l+1)}$ & 0.433 & $-0.405$ & 0.00557 & $-25.48$ & $\mathbf{0.628}$ \\
 & $l(l+1)$ & 0.437 & $-0.399$ & 0.0733 & $-26.39$ & 0.665 \\
\hline
cluster (27) & $0$ & 0.325 & $-0.291$ & -- & $-20.87$ & 0.836 \\
 & $l(l+1)/\rho'$ & 0.330 & $-0.295$ & 10.92 & $-22.05$ & 0.807 \\
 & $\rho'\sqrt{l(l+1)}$ & 0.320 & $-0.284$ & 0.000965 & $-21.30$ & $\mathbf{0.735}$ \\
 & $l(l+1)$ & 0.328 & $-0.292$ & 0.0504 & $-21.93$ & 0.796 \\
\hline\hline
\end{tabular*}
\end{table*}

\begin{table*}[htb]
\caption{Same as Table~\ref{tab:fitting_results}, but for datasets combining different decay modes.}
\label{tab:combined_results}
\centering
\small
\begin{tabular*}{\textwidth}{@{\extracolsep{\fill}}llccccc@{}}
\hline\hline
Dataset & $f_l$ & $a$ & $b$ & $c$ & $d$ & RMSD \\
\hline
proton+$\alpha$ (273) & $0$ & 0.417 & $-0.459$ & -- & $-19.32$ & 1.204 \\
 & $l(l+1)/\rho'$ & 0.430 & $-0.434$ & 3.370 & $-22.90$ & $\mathbf{0.760}$ \\
 & $\rho'\sqrt{l(l+1)}$ & 0.416 & $-0.461$ & 0.00716 & $-19.61$ & 0.908 \\
 & $l(l+1)$ & 0.426 & $-0.451$ & 0.0969 & $-21.37$ & 0.783 \\
\hline
proton+cluster (74) & $0$ & 0.262 & $-0.230$ & -- & $-14.12$ & 1.221 \\
 & $l(l+1)/\rho'$ & 0.301 & $-0.271$ & 2.123 & $-17.28$ & $\mathbf{0.781}$ \\
 & $\rho'\sqrt{l(l+1)}$ & 0.250 & $-0.217$ & 0.001085 & $-13.75$ & 1.187 \\
 & $l(l+1)$ & 0.282 & $-0.250$ & 0.0839 & $-16.29$ & 0.865 \\
\hline
$\alpha$+cluster (253) & $0$ & 0.422 & $-0.403$ & -- & $-23.93$ & 1.072 \\
 & $l(l+1)/\rho'$ & 0.423 & $-0.403$ & 5.146 & $-24.33$ & $\mathbf{0.896}$ \\
 & $\rho'\sqrt{l(l+1)}$ & 0.419 & $-0.401$ & 0.00143 & $-23.85$ & 1.037 \\
 & $l(l+1)$ & 0.422 & $-0.403$ & 0.0665 & $-24.24$ & 0.922 \\
\hline
all (300) & $0$ & 0.384 & $-0.365$ & -- & $-21.12$ & 1.607 \\
 & $l(l+1)/\rho'$ & 0.416 & $-0.396$ & 3.957 & $-23.64$ & $\mathbf{0.963}$ \\
 & $\rho'\sqrt{l(l+1)}$ & 0.381 & $-0.363$ & 0.00222 & $-21.08$ & 1.559 \\
 & $l(l+1)$ & 0.400 & $-0.380$ & 0.112 & $-22.70$ & 1.191 \\
\hline\hline
\end{tabular*}
\end{table*}

\section{Results and discussion}

\subsection{Data and fitting procedure}\label{sec:data}

The experimental data considered in this work cover proton, $\alpha$, and heavier-cluster radioactivity. The proton-decay data comprise the 44 transitions listed in Table II of Ref.~\cite{Qi2012Proton}, with the data for $^{185}$Bi updated~\cite{Doherty2021Bi185}, and are supplemented by the subsequently discovered proton emitters $^{116}$La~\cite{Zhang2022La116}, $^{149}$Lu~\cite{Auranen2022Lu149}, and $^{188}$At~\cite{Kokkonen2025At188}, yielding 47 cases. For $\alpha$ decay, we adopt 208 transitions from Table~4 of Ref.~\cite{Soylu2021} and add 18 transitions. These comprise the decays of the newly discovered nuclei $^{160}$Os~\cite{BRISCOE2023138310,Yang2024Os160}, $^{170}$Hg~\cite{Hilton2019Hg170}, $^{178}$Pb~\cite{Badran2016Pb178}, $^{214}$U~\cite{Zhang2021U214}, $^{272}$Hs and $^{276}$Ds~\cite{Oganessian2023Ds276}, and $^{288}$Lv~\cite{Oganessian2025}, together with recent measurements for $^{104}$Te and $^{108}$Xe~\cite{Cox2026Te104}, $^{146}$Sm~\cite{Chiera2024Sm146}, $^{154}$Dy~\cite{Chiera2022Dy154}, $^{174}$Hf~\cite{Belli2025Hf174}, $^{216,218}$U~\cite{Zhang2021U214}, $^{284}$Cn~\cite{SamarkRoth2021}, $^{284}$Fl~\cite{Oganessian2025}, $^{286}$Fl~\cite{Gates2024}, and $^{288}$Fl~\cite{SamarkRoth2021}. For heavier-cluster radioactivity, we adopt 27 transitions from Table~3 of Ref.~\cite{Soylu2021}.

\begin{figure*}[htb]
  \centering
  \includegraphics[width=0.9\textwidth]{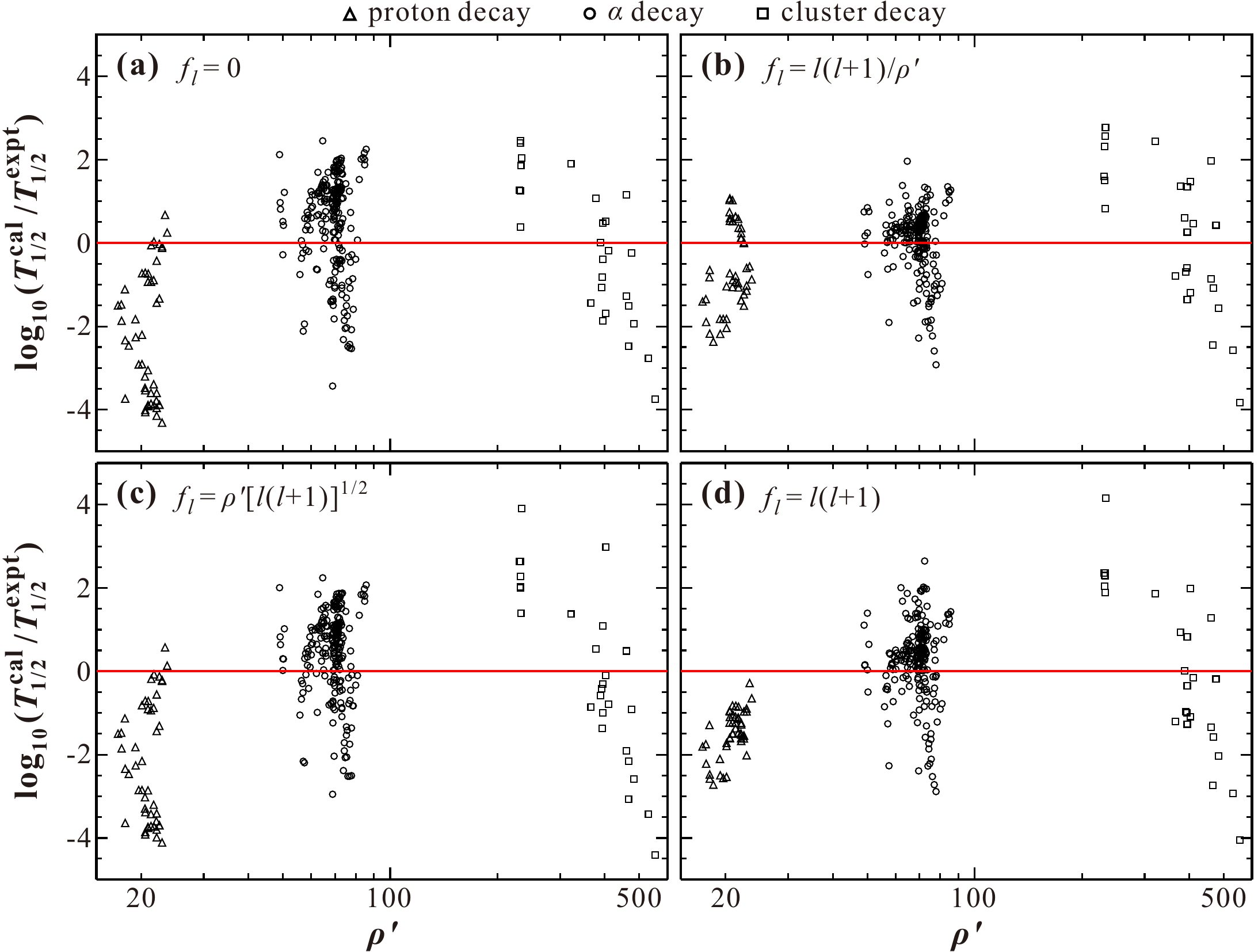}
\caption{Residuals $\log_{10}(T_{1/2}^{\rm cal}/T_{1/2}^{\rm expt})$ as functions of $\rho'$ (on a logarithmic scale) for the four choices of $f_l$ in Eq.~\eqref{eq2}. The calculated half-lives are obtained using the coefficients for the ``all'' dataset in Table~\ref{tab:combined_results}. Triangles, circles, and squares represent proton, $\alpha$, and heavier-cluster decays, respectively. The red horizontal lines indicate zero residual.}
 \label{fig1}
\end{figure*}

For each of the four forms of $f_l$ in Eq.~\eqref{eq2}, the free coefficients in Eq.~\eqref{eq1} are determined by unweighted least-squares fits to the logarithms of the experimental half-lives. The fits are performed separately for each decay mode and for their combinations, with the coefficients independently determined for each dataset. The fitting accuracy is quantified by the RMSD, defined as
\begin{equation}
\sigma=\sqrt{\frac{1}{N}\sum_{i=1}^{N}
\left[
\log_{10}T_{1/2,i}^{\mathrm{cal}}
-\log_{10}T_{1/2,i}^{\mathrm{expt}}
\right]^2},
\label{eq:rmsd}
\end{equation}
where $N$ is the number of decay transitions in the corresponding dataset, and $T_{1/2}^{\mathrm{cal}}$ and $T_{1/2}^{\mathrm{expt}}$ denote the calculated and experimental half-lives, respectively.

\subsection{Individual decay modes}
The fitted coefficients and corresponding RMSD values for the individual decay modes are listed in Table~\ref{tab:fitting_results}. Compared with the original UDL ($f_l=0$), all three angular-momentum-dependent forms yield lower RMSD values. The improvement is largest for proton decay, where the RMSD falls from 1.305 to 0.432--0.460. This shows that an angular-momentum term is needed in the UDL. The three corrected forms nevertheless give comparable RMSD values for each decay mode. This similarity arises because $\rho'$ varies little within each decay mode, with typical values of about 20, 70, and 400 for proton, $\alpha$, and heavier-cluster decay, respectively. The differences among the three forms of $f_l$ can therefore be largely absorbed into the independently fitted coefficients, so the three forms perform almost equally well for individual decay modes.

The fitted coefficients can also be compared with the values implied by the Coulomb--Hankel functions. For proton decay, the fitted $c=2.515$ agrees with $c_{\rm eff}\approx2.4$--$2.7$, indicating that the $l$ dependence of proton-decay half-lives is almost entirely due to the centrifugal barrier. For $\alpha$ decay, the fitted $c=5.045$ is about twice $c_{\rm eff}\approx2.4$--$2.8$. Since Eq.~\eqref{eq4} neglects the $l$ dependence of the formation amplitude, the excess can be attributed to additional hindrance of $\alpha$ transitions with $l>0$~\cite{PhysRevC.92.044302}. Most of these are unfavored transitions in odd-$A$ and odd-odd nuclei. For heavier-cluster emission, the fitted $c=10.92$ is about five times $c_{\rm eff}\approx2.0$--$2.3$, which may indicate an even larger relative contribution from formation hindrance.

\subsection{Combined decay modes}

The fitted coefficients and corresponding RMSD values for the combined decay datasets are listed in Table~\ref{tab:combined_results}. In contrast to the individual fits, the $f_l=l(l+1)/\rho'$ form yields the lowest RMSD for all four combined datasets. In particular, for the full dataset of 300 decay transitions, it reduces the RMSD from 1.607 for the original UDL to 0.963, compared with 1.559 and 1.191 for the $f_l=\rho'\sqrt{l(l+1)}$ and $f_l=l(l+1)$ forms, respectively.

This advantage is further illustrated by the residual distributions in Fig.~\ref{fig1}, where the $f_l=l(l+1)/\rho'$ form exhibits the tightest clustering around zero and the smallest systematic underestimation of proton-decay half-lives. Unlike the individual fits, a combined fit must describe different decay modes with a common set of coefficients, while $\rho'$ increases from around 20 for proton decay to around 400 for heavier-cluster decay. For a given $l$, the centrifugal potential, $V_{\rm cent}(R)=\hbar^2 l(l+1)/(2\mu R^2)$, is much stronger for proton emission because of its small reduced mass. The $l(l+1)$ term~\cite{Ma2023} has no explicit $\rho'$ dependence, so its contribution can only be scaled by a common coefficient across decay modes. The $\rho'\sqrt{l(l+1)}$ term~\cite{Soylu2021} even increases with $\rho'$, opposite to the expected decrease in the centrifugal-barrier contribution. The $l(l+1)/\rho'$ term~\cite{Qi2012Proton} instead decreases with $\rho'$, as expected and consistent with the leading-order $R$-matrix result derived in Sec.~\ref{sec:theory}. Accordingly, only the $l(l+1)/\rho'$ form substantially reduces this underestimation and provides a balanced description across the three decay modes.

The central idea of the UDL is to provide a unified description of charged-particle radioactivity within the $R$-matrix framework. Introducing an angular-momentum term extends the original UDL to encompass both $l=0$ and $l>0$ transitions. Following the same unifying principle, the angular-momentum term should have a common functional form and coefficient across proton, $\alpha$, and heavier-cluster decay, while accounting for the different sensitivities of their half-lives to $l$. The present analysis shows that the $R$-matrix-motivated $l(l+1)/\rho'$ term satisfies these requirements and, of the forms considered here, gives the best overall description across decay modes. We therefore recommend the following angular-momentum-dependent UDL:
\begin{equation}
\log_{10}T_{1/2}=a\chi'+b\rho'+c\,l(l+1)/\rho'+d,
\label{eq:global_udl}
\end{equation}
with $a=0.416$, $b=-0.396$, $c=3.957$, and $d=-23.64$, corresponding to the ``all'' dataset in Table~\ref{tab:combined_results}. For $l=0$, this expression reduces to the original UDL form~\cite{Qi2009UDL}, while for $l>0$ it incorporates the centrifugal-barrier contribution within the same parametrization. It thus provides a basis for extending systematic studies of $\alpha$ and heavier-cluster radioactivity beyond ground-state-to-ground-state decays of even-even nuclei~\cite{Zhang2026Cluster}.

\section{Summary}

We have studied the angular-momentum dependence of the UDL for proton, $\alpha$, and heavier-cluster radioactivity. Although the centrifugal effect can be calculated exactly from the Coulomb--Hankel functions, a compact analytic form shows how it scales with the properties of the decay products and keeps the decay law simple. At leading order in the WKB expansion, the $R$-matrix expression gives an angular-momentum term approximately proportional to $l(l+1)/\rho'$. Calculations with the exact Coulomb--Hankel functions confirm this scaling and yield nearly the same effective coefficient for all three decay modes. All three forms of the angular-momentum term proposed in the literature describe individual decay modes with comparable accuracy. For $f_l=l(l+1)/\rho'$, the fitted coefficient agrees with $c_{\rm eff}$ for proton decay but exceeds it for $\alpha$ and heavier-cluster emission, suggesting additional formation hindrance for $l>0$. In combined fits, however, only the $l(l+1)/\rho'$ term has the correct scaling. It gives the lowest RMSD for all four combined datasets: 0.963 when all three decay modes are fitted together, compared with 1.559 and 1.191 for the $\rho'\sqrt{l(l+1)}$ and $l(l+1)$ terms, respectively. It also substantially reduces the systematic underestimation of proton-decay half-lives found with the original UDL and the other two forms. We therefore recommend Eq.~\eqref{eq:global_udl} as a unified decay law for charged-particle radioactivity, for predicting competing decay modes in unknown nuclei and for guiding future experiments.

\begin{acknowledgments}
This work was supported by the National Natural Science Foundation of China (Grants No. 12405140 and No. 12135004).
\end{acknowledgments}

\bibliographystyle{apsrev4-2}
\bibliography{references}

\end{document}